\documentclass[sigconf,nonacm]{acmart}

\AtBeginDocument{%
  }

\usepackage{makecell}

\usepackage{colortbl}
\newcommand{\rowrule}{\arrayrulecolor{black!25}\midrule\arrayrulecolor{black}}

\newcommand{\diary}[1]{\textsf{#1}}
\newcommand{\interview}[1]{\textit{#1}}

\newcommand{\file}[1]{{\setlength{\fboxsep}{1pt}\setlength{\fboxrule}{0.4pt}\fcolorbox{black!50}{black!6}{\kern1pt\upshape\ttfamily #1\kern1pt}}}

\begin{document}

\title[Whose Abilities, Whose Accountability?]{Whose Abilities, Whose Accountability?: Understanding ADHD Software Developers' Strengths, Burdens, and Steadiness in Vibe Coding}

\author{Joonyoung Park}
\orcid{0009-0008-5003-6673}
\affiliation{%
  \institution{Department of Industrial Design}
  \institution{KAIST}
  \city{Daejeon}
  \country{Republic of Korea}
}
\email{joonyoung@kaist.ac.kr}

\author{Se Hee Kim}
\orcid{0009-0005-6903-7420}
\affiliation{%
  \institution{Department of Industrial Design}
  \institution{KAIST}
  \city{Daejeon}
  \country{Republic of Korea}
}
\email{seheekim@kaist.ac.kr}

\author{Hyunji Huh}
\orcid{0009-0008-5887-8066}
\affiliation{%
  \institution{Department of Industrial Design}
  \institution{KAIST}
  \city{Daejeon}
  \country{Republic of Korea}
}
\email{hyunjihuh@kaist.ac.kr}

\author{Dasom Choi}
\orcid{0000-0002-3392-6243}
\affiliation{%
  \institution{Department of Design}
  \institution{National University of Singapore}
  \city{Singapore}
  \country{Singapore}
}
\email{dasom@nus.edu.sg}

\author{Hwajung Hong}
\orcid{0000-0001-5268-3331}
\affiliation{%
  \institution{Department of Industrial Design}
  \institution{KAIST}
  \city{Daejeon}
  \country{Republic of Korea}
}
\email{hwajung@kaist.ac.kr}

\begin{abstract}

ADHD software developers' traits often surfaced as difficulties in conventional programming, where progress requires continuous attention across every step of implementation. Vibe coding delegates implementation to AI agents, shifting programming from writing code to setting directions and orchestrating agent work. This reorganization of programming work raises the question of how vibe coding interacts with ADHD traits. Using 3-day diaries and interviews with 19 ADHD software developers, we found vibe coding aligned with how they already worked, letting them turn divergent ideas into prototypes, orchestrate parallel tasks, and complete projects through interest-driven focus. Yet this interaction also burdened ADHD software developers, as broadened contexts drained interest and sessions lacked stopping points. To sustain work across days, participants valued steadiness: making progress during low focus and stopping before exhaustion. We propose design implications for vibe coding tools to preserve nonlinear exploration, coordinate agent work with attention, and share responsibility for stopping.
\end{abstract}

\maketitle

\section{Introduction}~\label{sec:introduction}

Software development is a field where people with diverse cognitive styles have contributed new forms of creativity and problem solving~\cite{MorrisEtAlUnderstanding2015, AnnabiEtAlIts2017}. Technology workplaces have recognized this through neurodiversity inclusion and hiring initiatives that draw on strengths such as pattern recognition, analytical focus, and unconventional approaches to complex problems~\cite{AustinEtAlNeurodiversity, KrzeminskaEtAlAdvantages2019}. Among neurodivergent developers, attention-deficit hyperactivity disorder (ADHD) software developers are one of the largest groups~\cite{stackoverflow2022survey}. Their attention follows interest rather than assignment, moving across ideas and deepening around problems they find engaging~\cite{LiebelEtAlChallenges2024, NewmanEtAlGet}. These traits carry potential for creativity, idea generation, and deep interest-driven focus~\cite{WhiteEtAlCreative2011, LiebelEtAlChallenges2024}.

Yet in conventional programming, where the developer produced the implementation directly and project progress depended on their sustained attention across every step regardless of how engaging it was~\cite{MeskeEtAlVibe2025,ParninEtAlProgrammer2012,MaEtAlBreaking2024},
these traits have typically surfaced as difficulties. Under this condition, starting tasks, maintaining focus through repetitive implementation, and resuming work after interruptions became persistent obstacles~\cite{NewmanEtAlGet, GamaEtAlUnderstanding2023}. ADHD software developers have developed strategies to manage these obstacles: decomposing work into smaller steps, externalizing what they need to remember, using body doubling to get started~\cite{LiebelEtAlChallenges2024, NewmanEtAlGet,GamaEtAlSocioTechnical2025,EagleEtAlIt2024}, and more recently drawing on large language model (LLM) chatbots to generate repetitive code and work through unfamiliar problems~\cite{JamshedEtAlRethinking2025, PintoEtAlLittle2025,TazikeEtAlIt2026}. Yet whether manual or LLM-assisted, these strategies all amount to additional, invisible work to adapt to this premise: the environment stays as it is, and the developer adjusts~\cite{JamshedEtAlRethinking2025,StarEtAlLayers,DasEtAlAccessible2021}.

Vibe coding reorganizes this premise of work in conventional programming. Coined by Karpathy in early 2025~\cite{karpathy2025vibecoding}, the term refers to programming in which a software developer describes an intended outcome in natural language and an artificial intelligence (AI) agent carries out the implementation---exploring the project's context, editing files, running the code, and iterating on the result---without requiring the developer to monitor each step~\cite{PimenovaEtAlGood2025, LiEtAlVibe2026, MeskeEtAlVibe2025}. Consequently, the developer's primary work shifts from writing code to setting goals and orchestrating what the agent does~\cite{sarkar2025vibecoding, ElgendyEtAlResponsible2026}, and their attention can remain on the problem itself rather than on every step of the implementation~\cite{MeskeEtAlVibe2025}.
Therefore, the traits of ADHD software developers that conventional programming turned into difficulties and the way vibe coding reorganizes programming work are likely to interact, reshaping what counts as a strength and what becomes difficult.

With this background, we aimed to understand how ADHD software developers' ways of working change when agents take on implementation, what demands vibe coding places on them, and where the responsibility for addressing those demands falls. We asked 19 ADHD software developers to vibe-code self-selected projects over 3 days while keeping a diary, and then conducted a 60-minute debrief interview with each participant.
Our findings reveal that under vibe coding, ADHD software developers drew on the very traits that conventional programming had constrained as strengths. When agents could turn divergent ideas into actionable prototypes directly, participants who had stalled at starting recognized their tendency to generate multiple alternatives as an asset. Drifting across tasks became the ability to orchestrate multiple agent sessions, and interest-driven focus that had broken during repetitive implementation now carried from idea to completion.
Yet vibe coding also expanded what participants had to keep track of: multiple tasks, agent sessions, prototype branches, and records of what the agents had changed. Without repetitive implementation to interrupt their focus and end the workday, many worked until stopped by a usage limit or exhaustion.
In response, participants articulated steadiness as a value of their own, by which they meant sustaining progress when focus was low and stopping before exhaustion.

The contribution of our study is threefold. First, we provide an empirical account of how ADHD software developers' cognitive traits interacted with the way vibe coding organizes programming work, showing that whether these traits supported or hindered their work depended on how that work was organized, not on the traits alone. Second, we show that the burden of managing a wider context and stopping work fell on developers rather than on the tool, and propose sustaining progress without pushing into exhaustion as a criterion that grounds the tool's accountability to the developer.
Third, we derive design implications for vibe coding tools from what ADHD software developers' experiences reveal about them:
preserve branches of nonlinear exploration, coordinate concurrent agent work around developers' shifting priorities and attention, and make stopping and returning part of the system's responsibility.

\section{Related Work}

In this section, we situate our work within two bodies of research. First, we examine how vibe coding shifts programming work from implementation to orchestration and how the consequences of that shift differ across developers. Second, we review how ADHD software developers' cognitive traits have operated as both strengths and difficulties in conventional programming, and how they have developed strategies that place the burden of adaptation on themselves. Together, these bodies of work frame the question of what happens when the condition that shaped ADHD software developers' adaptation changes.

\subsection{Vibe Coding and the Changing Work of Programming}\label{subsec:rw-vibe-coding}

The term \textit{vibe coding} was introduced by Karpathy to describe a way of programming in which software developers interact with AI in natural language and accept generated code without closely inspecting it~\cite{karpathy2025vibecoding}. Subsequent work uses the term more broadly: developers state goals in natural language, and AI systems generate, execute, and revise the implementation~\cite{MeskeEtAlVibe2025, sarkar2025vibecoding, siddeeq2026vibe}. In this broader usage, what distinguishes vibe coding from earlier code generation is that developers delegate implementation to an agent across multiple steps, instead of translating each suggestion into code themselves~\cite{MeskeEtAlVibe2025,ChenEtAlCode2026}.

As coding agents take on implementation, environment setup, debugging, and revision, the developer's work shifts from writing code to directing and overseeing these processes, what researchers call orchestration~\cite{ElgendyEtAlResponsible2026, MeskeEtAlVibe2025}. In practice, the developer specifies goals in enough detail for the agent to act, provides project context the agent lacks, tracks changes across files and dependencies, and decides when to intervene or edit the code directly~\cite{huang2025professional, DhanorkarEtAlHuman2026}. Yet keeping an accurate picture of the project as the agent modifies it and judging the correctness of what the agent produces are themselves demanding~\cite{MozannarEtAlReading2024, LiEtAlVibe2026}. Therefore, developers can build more and build faster, yet project state becomes harder to track and it is less clear who is responsible for the result~\cite{PimenovaEtAlGood2025, TholanderJonsson2026}.

A growing body of research shows that this shift plays out differently depending on who the developer is. Vibe coding has lowered the barrier to programming for developers with widely different backgrounds, work styles, and ways of thinking~\cite{ChouEtAlBuilding2025, GengEtAlExploring2026, PimenovaEtAlGood2025}. But the consequences of that access are not uniform. Professional experience and position in a workplace shape what developers choose to delegate and which parts of orchestration become difficult: junior team members rely on vibe coding more heavily but face reputational risks for doing so, while senior developers are more likely to distrust the output altogether~\cite{FengEtAlJunior2026, LiEtAlVibe2026}. For programmers who use screen readers, coding agents removed longstanding barriers to navigating codebases but introduced new ones around tracking what the agent had changed~\cite{ChenEtAlProgrammers2026}. Building on this, developers whose cognitive traits shape how they manage attention, start tasks, and sustain engagement over time are likely to meet this change in their own ways, as they have with earlier technologies~\cite{TazikeEtAlIt2026, KhanEtAlEvaluating2024, CarikEtAlExploring2025}, and their experience is worth examining closely.

\subsection{ADHD Software Developers and Their Adaptation to Programming Work}\label{subsec:rw-adhd-developers}

Neurodivergent individuals bring recurring strengths to professional work~\cite{AustinEtAlNeurodiversity}. Prior work on neurodivergent professionals consistently finds that they think divergently, recognize patterns others miss, and concentrate deeply when work engages them~\cite{CopeEtAlStrengths2022, CruzEtAlExperiences2026}. These strengths are often narrowly framed as detail orientation or tolerance for repetition, but they reflect broader cognitive abilities such as systems thinking and creative design~\cite{AnnabiEtAlIts2017}. Software development is known to be one of the fields where these abilities of neurodivergent individuals are especially visible, in phases such as exploring ideas, prototyping, and debugging~\cite{KrzeminskaEtAlAdvantages2019, CruzEtAlExperiences2026, MorrisEtAlUnderstanding2015, LiebelEtAlChallenges2024}.

Among neurodivergent conditions reported by software developers, ADHD is widely represented. In a 2022 industry survey, 10.6\% of respondents identified themselves as having a concentration or memory disorder such as ADHD, the most frequently selected response in the survey's neurodiversity section~\cite{stackoverflow2022survey}. ADHD software developers tend to think divergently, jumping across ideas and possibilities where others stay on a single track~\cite{WhiteEtAlCreative2011, LiebelEtAlChallenges2024}. When a problem catches their interest, they can focus deeply for hours, working through complexity that others might step away from~\cite{LiebelEtAlChallenges2024,HupfeldEtAlLiving2019}.
However, these same traits could make other parts of programming difficult~\cite{WhiteEtAlCreative2011}. For example, ADHD software developers were reported to struggle with starting a task that does not immediately engage them, staying with it once the novelty fades, estimating how long work will take, and picking up where they left off after an interruption~\cite{NewmanEtAlGet, GamaEtAlUnderstanding2023}.

To manage these difficulties, ADHD software developers have been left to devise their own workarounds~\cite{NewmanEtAlGet,GamaEtAlUnderstanding2023}. For instance, they externalize working memory, break tasks into smaller units, use timers or body doubling to initiate work, and modify when and where they program~\cite{LiebelEtAlChallenges2024, NewmanEtAlGet, GamaEtAlSocioTechnical2025, EagleEtAlIt2024}. Generative AI has more recently extended several of these same strategies as auxiliary support. Specifically, recent tools scaffold task initiation by breaking overwhelming tasks into manageable steps~\cite{TazikeEtAlIt2026, JamshedEtAlRethinking2025}, act as a body double that keeps users on track with their tasks~\cite{PintoEtAlLittle2025}, and monitor developer activity to prompt re-engagement and guide stalled work~\cite{shah2025tether}. Whether manual or AI-assisted, these approaches help developers regulate their attention without changing the premise of conventional programming: implementation advances only while the developer is actively engaged~\cite{MeskeEtAlVibe2025, ParninEtAlProgrammer2012, MaEtAlBreaking2024}, so starting, sustaining, and resuming work each require managing one's own attention first.

However, these strategies share a structural limitation, since they ask developers to do additional work to adapt themselves to an environment that presupposes sustained, self-regulated attention~\cite{GlazkoEtAlAutoethnographic2025,JamshedEtAlRethinking2025, pimenova2026two}. This work enables developers to engage in programming, yet it often goes unrecognized: externalizing memory, setting timers, restructuring one's schedule, and managing sensory input remain largely invisible in accounts of programming productivity~\cite{JohnsonEtAlDont2026, StarEtAlLayers,DasEtAlAccessible2021}. Research on accessibility and neurodiversity within HCI helps explain why this labor is required. It has argued that difficulties at work arise not from cognitive traits alone but from how work is organized around them~\cite{mankoff2010disability, le2024human}. When the way an environment structures attention does not match how a developer regulates it, the strategies described above place the responsibility for closing that gap on the developer. Ability-based design reframes this: systems should adapt to users' abilities rather than placing the burden of adaptation solely on users~\cite{wobbrock2011ability}.

Drawing on this line of research, vibe coding presents a critical context for examining how ADHD software developers experience the move from implementation to orchestration. Their cognitive traits carry both creative strengths and attentional difficulties, and the strategies they have built place the cost of adaptation on the developer. Vibe coding removes the condition those strategies address, yet orchestration introduces its own requirements for attention, context tracking, and judgment.
Therefore, this study investigates how ADHD cognitive traits interact with this new organization of work in developers' own projects.

\section{Methods}

Our study examines how vibe coding aligns with ADHD software developers' existing practices to expand their scope of work and recognition, while intersecting with their cognitive traits to create new burdens around managing context and stopping work.
To this end, we conducted a study in which participants vibe-coded self-selected projects for three days while keeping a diary, and then took part in a debrief interview. Below, we describe how we recruited participants, designed and conducted the study, and analyzed the data, as well as the ethical considerations that guided the study.

\subsection{Participants}

\begin{table*}[!ht]
  \centering
  \caption{Demographics of our participants. Tools lists the vibe coding tools each participant used, and Monthly spend gives the reported monthly cost of their paid plans.}
  \Description{Nine columns (ID, Age, Gender, Diagnosis, Current Occupation, Programming experience, Industry experience, Tools, and Monthly spend in USD) across 20 rows for P1 through P20; P10's row contains dashes because they withdrew. Among the 19 remaining participants, ages range from 22 to 32, with 9 male and 10 female participants; 9 have a formal ADHD diagnosis and 10 are self-diagnosed. Occupations include graduate students, undergraduate students, and software developers, with several holding dual roles. Thirteen have 5 or more years of programming experience and 6 have 3 to 5 years; industry experience ranges from none to 5 or more years. Participants primarily used Claude Code and Codex, with 3 using multiple tools and 1 each using GitHub Copilot, OpenCode, or Antigravity. Reported monthly spend ranges from 22 to 440 USD.}
  \label{tab:demographics}
  \setlength{\tabcolsep}{4pt}
  \small
  \begin{tabular*}{\textwidth}{@{\extracolsep{\fill}} c c c c l c c >{\raggedright\arraybackslash}p{2.2cm} c}
    \toprule
    ID & Age & Gender & Diagnosis & Current Occupation & \makecell{Programming\\experience} & \makecell{Industry\\experience} & Tools & \makecell{Monthly\\spend\\(USD)} \\
    \midrule
    P1  & 27 & M & Self-diagnosed & Grad. student                          & $\geq$5 years & -- & Codex & 220 \\
    \rowrule
    P2  & 26 & F & Self-diagnosed & Grad. student                          & $\geq$5 years & 1--3 years & Claude Code & 22 \\
    \rowrule
    P3  & 25 & F & Self-diagnosed & Grad. student                          & $\geq$5 years & -- & Claude Code & 110 \\
    \rowrule
    P4  & 25 & M & Self-diagnosed & Undergrad. student; software developer & 3--5 years    & 3--5 years & Claude Code, Codex, OpenCode & 440 \\
    \rowrule
    P5  & 28 & F & ADHD           & Grad. student                          & $\geq$5 years & -- & Codex & 120 \\
    \rowrule
    P6  & 23 & F & Self-diagnosed & Undergrad. student                     & 3--5 years    & $<$1 year & Claude Code & 22 \\
    \rowrule
    P7  & 25 & F & Self-diagnosed & Undergrad. student                     & $\geq$5 years & $<$1 year & Claude Code & 22 \\
    \rowrule
    P8  & 31 & F & ADHD           & Grad. student                          & $\geq$5 years & $\geq$5 years & Claude Code & 220 \\
    \rowrule
    P9  & 28 & M & ADHD           & Software developer; service designer   & 3--5 years    & 1--3 years & Codex &  100 \\
    \rowrule
    P10\textsuperscript{*} & -- & -- & -- & -- & -- & -- & -- & -- \\
    \rowrule
    P11 & 24 & M & ADHD           & Undergrad. student; software developer & $\geq$5 years & $<$1 year & Codex & 200 \\
    \rowrule
    P12 & 30 & M & ADHD           & Software developer                     & $\geq$5 years & $\geq$5 years & Claude Code & 220 \\
    \rowrule
    P13 & 31 & F & ADHD           & Software developer                     & $\geq$5 years & $\geq$5 years & Claude Code & 200 \\
    \rowrule
    P14 & 22 & F & Self-diagnosed & Undergrad. student                     & 3--5 years    & $<$1 year & GitHub Copilot & 30 \\
    \rowrule
    P15 & 25 & F & Self-diagnosed & Software developer                     & $\geq$5 years & 1--3 years & Codex & 110 \\
    \rowrule
    P16 & 29 & M & Self-diagnosed & Software developer                     & 3--5 years    & 1--3 years & Claude Code & 220 \\
    \rowrule
    P17 & 32 & M & ADHD           & Software developer; entrepreneur       & $\geq$5 years & $\geq$5 years & Claude Code, Codex & 400 \\
    \rowrule
    P18 & 28 & M & Self-diagnosed & Grad. student                          & $\geq$5 years & -- & Claude Code & 250 \\
    \rowrule
    P19 & 25 & F & ADHD           & Grad. student                          & $\geq$5 years & $<$1 year & Codex & 22 \\
    \rowrule
    P20 & 25 & M & ADHD           & Undergrad. student                     & 3--5 years    & $<$1 year & Antigravity, Claude Code & 22 \\
    \bottomrule
  \end{tabular*}
  \par\vspace{2pt}
  {\raggedright\small \textsuperscript{*}P10 withdrew partway through the study, and their demographics are omitted.\par}
\end{table*}

Because our study explores how vibe coding interacts with the everyday work of ADHD software developers, we applied three selection criteria: (1) adults who have been diagnosed with ADHD or who identify themselves as having ADHD; (2) individuals who have vibe-coded within the past year; and (3) those who are either professional software developers or students for whom software development is an everyday activity. We advertised our study in online communities for software developers in South Korea and in student developer groups at the first author's university.

All applicants first completed a pre-study survey covering demographics, their programming and vibe coding experience, whether they had received a formal ADHD diagnosis, and the six-item ASRS-v1.1 Screener~\cite{kessler2005world}. We intentionally included applicants who self-identified as having ADHD without a clinical diagnosis, since adult ADHD is substantially underdiagnosed due to systemic barriers (e.g., cost, limited access to assessment, stigma)~\cite{ginsberg2014underdiagnosis}. Thus, requiring a clinical diagnosis would have excluded a substantial and relevant portion of this population~\cite{le2024human}. Recruiting self-diagnosed participants is also an established, inclusive practice in neurodiversity research within HCI~\cite{chrismatheo2026advancing, ge2026co, choi2023love}. To ground this stance, we used the ASRS-v1.1 not to diagnose or confirm ADHD but to corroborate self-identification: applicants without a formal diagnosis were enrolled only if they met at least four of the six screener items, the established cutoff for symptoms consistent with adult ADHD~\cite{kessler2005world}. We applied no exclusion criteria beyond these requirements.

In turn, a total of 20 ADHD software developers enrolled in the study, and 19 completed all stages; one participant (P10) withdrew before completion. Table~\ref{tab:demographics} presents the demographics and assigned codes of these participants, with their occupations and experiences, as well as the vibe coding tools they used and the monthly cost of these tools. The 19 participants had a mean age of 26.79 years (range: 22-32, SD = 2.86), with nine identifying as male and 10 as female. Nine had received an ADHD diagnosis, while the remaining 10 self-identified as having ADHD on the basis of brief or self-assessment tests. All participants scored at or above the cutoff on the six-item ASRS-v1.1 Screener (Mean = 5.00, SD = 0.58). Eight of the participants were working as software developers at the time of the study, and seven had previous experience in the field. All participants reported using one or more vibe coding tools regularly at work or in academic research. Claude Code and Codex were the two tools they used most, while one participant each used Antigravity, GitHub Copilot, and OpenCode. Eighteen stated that they had been doing at least two-thirds of their software development through vibe coding over the past year, while P5 had only been using LLM chatbots until starting vibe coding two weeks before the study. All participants used paid plans for these tools, with reported monthly costs between USD 22 and 440. For compensation, we provided each participant with up to KRW 100,000 (\textit{approx.} USD 70), prorated by the stages they completed.

\subsection{Study Design}

We designed our study to reflect the nonlinear nature of participants' everyday work, which starts, stalls, and shifts direction in response to in-the-moment factors. Because all participants had already adopted vibe coding, our goal was not to capture initial adoption. Instead, we paired a 3-day diary, comprising daily work logs and a final reflection on shifts in goals and working styles, with a debrief interview built around individualized questions drawn from each participant's entries. Consistent with prior diary study methodology~\cite{zimmerman1977diary, rieman1993diary, whitby2023conversations}, this interview extended beyond the 3-day window, using recorded episodes to anchor retrospective accounts of prior work practices.

Drawing on recommendations for flexible protocols with ADHD participants~\cite{MurrayEtAlIlluminating2023, miguelez2018evaluating}, we kept the diary brief and asked participants to vibe-code on at least one of the 3 days rather than daily to avoid forced engagement. Accordingly, we treated inactive days not as noncompliance, but as meaningful data illustrating how work rhythms fluctuated with mood, schedule, interest, and energy. Following prior studies of programming and AI-assisted work~\cite{lam2026just, monge2025investigating, huang2025professional}, we also had participants work on self-selected projects they needed or were already developing rather than assigned tasks, as task selection, structuring, and switching were central to our inquiry. They were free to pursue any kind of project, revise their goals, or work on multiple projects in parallel.

Consistent with prior literature on vibe coding~\cite{LiEtAlVibe2026, MeskeEtAlVibe2025}, we counted as vibe coding only the use of tools that can explore a project's context in response to a natural-language request and directly generate or modify code and files (e.g., \textit{Claude Code~\cite{anthropic2025claudecode}, Codex~\cite{openai2025codex}, Cursor~\cite{cursor2026}, Lovable~\cite{lovable2024}}). Each participant used one or more of these tools during the study. Participants could use general-purpose chatbots as a supplement, but solely using a chatbot that only returned code snippets or explanations did not count as vibe coding activity.

Together, the diary and interview captured complementary dimensions of participants' work. Even within a 3-day window, the diary entries surfaced patterns that participants recognized as typical of their practice: day-to-day fluctuations in productivity, fatigue, sense of agency, and goals; the timing and rationale behind scope revisions; and the barriers that prevented work on inactive days. The interview, in turn, elicited retrospective accounts of how participants had worked prior to adopting vibe coding. Because our prompts targeted specific recorded moments rather than general impressions, these accounts remained grounded in concrete episodes and were strengthened by relating them to the diary record~\cite{rieman1993diary}.

\begin{figure*}[tp]
    \centering
    \includegraphics[width=\textwidth]{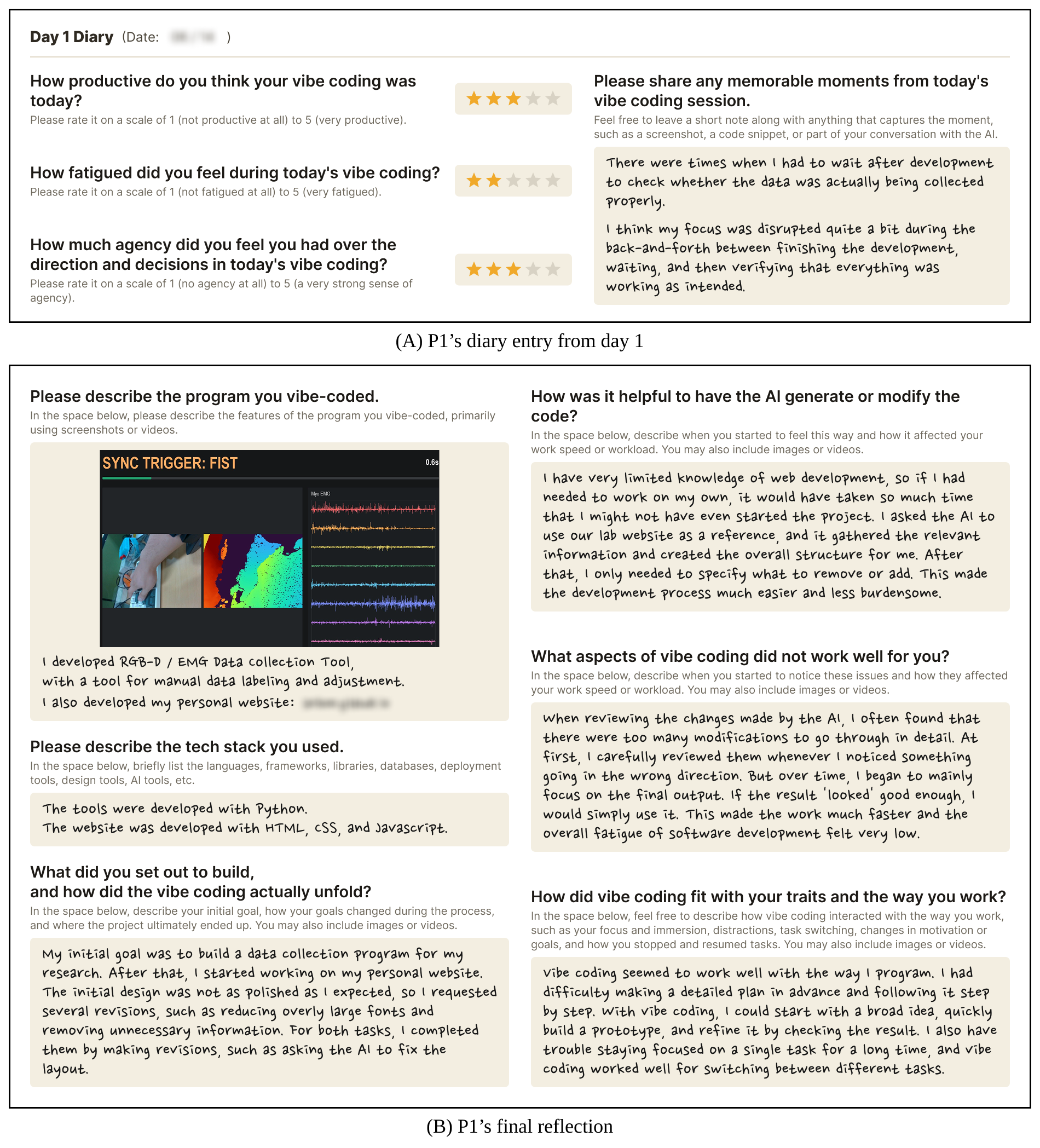}
    \caption{A reconstruction of P1's diary, originally recorded in Notion. (A) A day-1 entry, with three 1-to-5 ratings of productivity, fatigue, and sense of agency, followed by a free-text note on memorable moments. (B) The final reflection, written after the 3-day logging period, in which participants took stock of the project and of how their goals and working styles had changed. Entries were written in Korean and are translated here, and identifying details are blurred.}
    \Description{Two stacked rectangular panels with two-column layouts showing P1's structured diary entries. Panel A (Day 1 diary): A header displays "Day 1 Diary" with a blurred date. The left column shows three 5-star ratings: productivity rated 3 out of 5, fatigue rated 2 out of 5, and sense of agency rated 3 out of 5. The right column contains a shaded response box for memorable moments, where P1 notes that waiting after development to verify data collection and going back and forth between developing, waiting, and verifying disrupted their focus. Panel B (Final reflection): Six prompt-and-response sections are arranged in two columns. In the left column, under program description, a dark-themed interface screenshot labeled "SYNC TRIGGER: FIST" shows an RGB video feed of a fist, a color-coded depth map, and multiple EMG signal graphs; below it, P1 notes building an RGB-D/EMG data collection and manual labeling tool, plus a personal website (URL blurred). Under tech stack, P1 lists Python for the tools and HTML, CSS, and JavaScript for the website. Under initial goals and process, P1 explains starting with the research data collection tool before building the personal website, completing both by asking the AI for iterative layout and design revisions. In the right column, under how AI helped, P1 states that despite limited web development knowledge, referencing their lab website allowed the AI to build the overall structure so they only had to specify additions and removals. Under what did not work well, P1 notes that AI-generated changes were often too extensive to review in detail, leading them to shift from careful review to accepting outputs that looked good enough, which sped up work and lowered fatigue. Under fit with working style, P1 notes that vibe coding suited their preference for starting with a broad idea, prototyping quickly, refining by results, and switching between tasks rather than following a detailed step-by-step plan.}
    \label{fig:diary}
\end{figure*}

\subsection{Study Procedure}

Over the 3 days, participants completed an online diary using a predefined Notion~\cite{notion} template. Alongside the diary, we provided a study manual that participants could consult at any time. Each day, they rated their productivity, fatigue, and sense of agency over the direction and decisions of their work on a scale from 1 to 5, and described memorable moments with screenshots and short notes. They were free to work on each day's entry during the day and finalize it whenever they considered their work for that day finished. If an entry was missing, we sent a reminder at 8 a.m. the next morning. We set no minimum work time or daily progress requirement, but asked participants to engage in vibe coding on at least 1 of the 3 days. On days they did not work, they instead wrote why they had not worked and their circumstances at the time.

After the 3-day period, participants wrote a final reflection in their diary, in which they freely described the project they had worked on, how their initial goals had changed over the course of the work, what help and friction AI had introduced, and how vibe coding intersected with their ADHD traits and working styles. Figure~\ref{fig:diary} shows P1's day-1 entry and final reflection as an example.

We then reviewed the participant's diary entries to prepare individualized questions and conducted a 60-minute remote debrief interview. Following a semi-structured format, we asked not only about difficulties but also about the strengths participants saw in themselves, and we invited them to define their work rhythms in their own terms. All interviews were audio-recorded and transcribed after obtaining participants' consent.

\subsection{Data Analysis}

We used thematic analysis~\cite{braun2006using} to examine recurring patterns in how participants described the relationship between vibe coding and their existing ways of working. Throughout data collection, the research team met regularly to discuss preliminary observations that informed what we probed in subsequent interviews. After data collection, the first three authors independently coded all diary entries and interview transcripts, compared their codes, and discussed every disagreement until they reached consensus. We then consolidated the agreed codes into a shared set, which helped us identify patterns of meaning across participants' accounts and develop candidate themes. We iteratively refined these themes in team meetings by revisiting the original diaries and transcripts.

We analyzed data only from the 19 participants who completed the study, excluding the participant who withdrew (P10). We did not use the 1-to-5 daily ratings as a standardized scale for comparing participants. Instead, they served as cues for tracing each participant's day-to-day changes and for revisiting specific moments in the interviews. We also did not treat formally diagnosed and self-identified participants as hierarchically distinct groups or analyze them separately, following prior work~\cite{le2024human, EagleEtAlIt2024}. Likewise, we did not stratify participants by prior vibe coding experience, since our aim was not to examine how the interaction between vibe coding and ADHD traits in everyday programming varies by experience level.

\subsection{Ethical Considerations}

Our study was approved by the Institutional Review Board of the university where the first and corresponding authors are affiliated. Informed consent was obtained from all participants following a thorough explanation of the study's purpose, methods, and procedures. We also obtained explicit consent before each session for any audio recording. Participants could request a break or stop at any time during an interview.

The six-item ASRS-v1.1 Screener was administered solely to corroborate self-identification, not as a diagnostic instrument. We did not modify the screener or use it beyond this corroboration, such as classifying or comparing participants by severity. The scores were not disclosed to participants, nor did we offer them any clinical advice.

All collected data were anonymized using participant IDs, and personal data, such as names and contact information, were stored separately from the research data. When participants worked on job-related projects, we removed or generalized any information that could identify their affiliations, clients, or projects in the collected data and in quotations. They were also allowed to ask us to exclude particular statements they had made from the analysis.

\subsection{\texorpdfstring{Positionality}{Positionality}}

Our team includes researchers with backgrounds in HCI and inclusive design, as well as experience working with neurodivergent participants. All of us also have software development experience and have encountered how vibe coding reshapes programming work and introduces new tensions. While this familiarity helped us follow participants' accounts, we do not claim experiential equivalence with them and were careful not to project our own experiences onto theirs. With this in mind, we framed our questions so participants could describe their experiences in their own words, anchoring interviews in specific moments recorded in their diaries rather than asking about ADHD in general. During analysis, we returned to the original diaries and transcripts to ground our interpretations and used team discussions to check whether we went beyond what participants had said. Together, these practices helped us build a situated account of how our participants experienced vibe coding.

\section{Findings}

\begin{table*}[t]
  \centering
  \caption{Projects participants worked on during the study. Each row gives a participant's initial goal, overall outcome, and final deliverable, with outcomes labeled Achieved, Scope adjusted, or Learning. Days worked gives the number of the 3 days on which each participant vibe-coded.}
  \Description{Five columns (Participant, Days worked, Initial goal, Outcome, Final deliverable) across 20 rows for P1 through P20; P10's row contains dashes because they withdrew. Of the 19 remaining participants, 13 vibe-coded on all 3 days and 6 on 2 days. Eight achieved their initial goals, 10 adjusted scope, and 1 focused on learning. Projects span research tools, personal websites and portfolios, web utilities, mobile apps, and video games, with final deliverables ranging from deployed applications to partial prototypes, skeletons, and conceptual learning.}
  \label{tab:diary}
  \setlength{\tabcolsep}{4pt}
  \footnotesize
  \begin{tabular*}{\textwidth}{@{\extracolsep{\fill}} c c p{4.6cm} c p{6.0cm}}
    \toprule
    Participant & \makecell{Days\\worked} & Initial goal & Outcome & Final deliverable \\
    \midrule
    P1  & 3 & Research data collection program & Achieved & Implemented a data collection and labeling program; additionally built a personal homepage \\
    \rowrule
    P2  & 3 & Redesigning personal homepage and migrating routing structure & Achieved & Redesigned and migrated the structure, then deployed it to the lab server \\
    \rowrule
    P3  & 3 & Prototype of a research web system with an undetermined direction & Achieved & Implemented a prototype with a finalized direction after exploring several alternatives \\
    \rowrule
    P4  & 3 & Improving AI harness to submit for programming competition & Achieved & Improved the AI harness while editing the UI of the web system they are developing \\
    \rowrule
    P5  & 3 & Web pipeline for wearable sensor data detection & Scope adjusted & Implemented a sensor data visualization and analysis tool \\
    \rowrule
    P6  & 2 & Study planner with social features & Scope adjusted & Implemented a local, personal-use planner \\
    \rowrule
    P7  & 3 & Android app to limit short-form video usage & Learning & Learned the Android development environment and core concepts \\
    \rowrule
    P8  & 2 & Migrating a poster that they designed into an interactive web page & Scope adjusted & Implemented a card-style web prototype with some interactions \\
    \rowrule
    P9  & 2 & Web-based tool for generating reading journals & Achieved & Developed the tool with bookshelf, AI interview, and journal-generation features \\
    \rowrule
    P10\textsuperscript{*} & -- & -- & -- & -- \\
    \rowrule
    P11 & 3 & Designing and implementing a video game & Scope adjusted & Generated character assets and basic gameplay logic \\
    \rowrule
    P12 & 3 & Implementing a platform for hiring assessment & Achieved & Implemented a platform with a dashboard, scoring sheet, and explanatory materials \\
    \rowrule
    P13 & 3 & Node map and UI for new content in a work-related game & Achieved & Implemented the node map and UI, including scoring, rewards, and transition effects \\
    \rowrule
    P14 & 2 & Completing the portfolio section of a personal website & Scope adjusted & Improved the UI of the website \\
    \rowrule
    P15 & 3 & Investment comparison site based on community sentiment and stock chart & Scope adjusted & Restructured the site around the community sentiment \\
    \rowrule
    P16 & 2 & Rhythm game that auto-generates note charts from input music & Achieved & Added a music library, difficulty levels, and a practice mode to the auto-chart generation \\
    \rowrule
    P17 & 3 & Migrating a released iOS keyboard app to Android & Scope adjusted & Built the recommendation engine and migrated several features to Android \\
    \rowrule
    P18 & 2 & Video game that rewards focused time & Scope adjusted & Implemented a web MVP without several planned features \\
    \rowrule
    P19 & 3 & Migrating existing portfolio to a personal website & Scope adjusted & Developed the site skeleton without fully migrating the contents \\
    \rowrule
    P20 & 3 & Implementing and deploying a web-based tool that analyzes controversial text with multiple perspectives & Scope adjusted & Implemented the tool without deploying it \\
    \bottomrule
  \end{tabular*}
  \par\vspace{2pt}
  {\raggedright\footnotesize \textsuperscript{*}P10 withdrew partway through the study, and their entries are omitted.\par}
\end{table*}

Over the 3 days of the study, each participant vibe-coded a program that they wanted to build. Since we did not prescribe any specific task or process during the study, participants spent the 3 days deciding for themselves what to build, how far to take it, and when to change direction. As a result, what participants had developed by the end of the study period varied. Eight (P1--4, P9, P12, P13, P16) achieved their initial goal as stated, while four (P1, P2, P4, P16) took on extra work they had not planned to do. Ten (P5, P6, P8, P11, P14, P15, P17--20) participants adjusted the scope or direction of their goal as they went along. One participant, P7, set the initial goal aside altogether and instead followed their curiosity into the Android ecosystem, the history of smartphones, and Google's business model. Except for P10, all participants completed the study through to the end. Seven of them (P1, P3--5, P12, P13, P17) focused on tasks directly related to their jobs, while the other 12 participants (P2, P6, P7--9, P11, P14--16, P18--20) worked on side projects.
Table~\ref{tab:diary} summarizes each participant's initial goal and what they had developed by the end of the study.

Through the diaries and interviews, participants were asked to look back on the study period and express how their traits had played out in vibe coding. Diary entries show how participants' work unfolded during the study, while their comparisons with how they had worked before vibe coding rest on their recollections from interviews.

We organize our findings around two themes. First, we examine how the way of working that vibe coding called for matched how participants already worked, so that traits they had long managed as difficulties or left underused began to function as strengths and expanded the roles they could take on (§\ref{subsec:strengths}). Next, we turn to the tensions that arose where vibe coding met these same traits, and the values participants built for themselves in response (§\ref{subsec:tensions}).

\subsection{Rediscovering Strengths in Divergent Ideas, Task Orchestration, and Interest-Driven Focus}~\label{subsec:strengths}

In this section, we first look at how two traits that participants had long managed as difficulties became productive: turning divergent ideas into actionable prototypes and orchestrating multiple tasks without losing progress. We then examine how interest-driven focus, a strength they had always recognized but rarely sustained, carried their projects to completion. Finally, we describe how these changes expanded their roles in programming work.

\subsubsection{Turning Divergent Ideas into Actionable Prototypes}~\label{subsubsec:divergent}

Most participants (18/19) did not commit to a single idea before starting. They generated multiple alternatives toward the same goal, built quick versions of each, and figured out what to build by comparing what they had made. P4, a software developer, described this approach in their diary:
\begin{quote}
``\diary{Rather than spending a long time planning before I start, I first make something that is small and figure out the direction as I go.}''
\end{quote}

However, this approach depended on being able to turn ideas into something testable. Participants recalled that they first had to plan the work, research the tech stack, and set up the environment. This preparation raised the cost of creating even a first alternative and sometimes prevented them from starting at all. As ideas piled up but none reached even a first prototype, participants came to see this tendency as a challenge. P15, a software developer, described this experience in an interview: ``\interview{To make anything, I had to write a spec, choose a tech stack, and install everything one by one. (...) I get stuck right there. Once I got stuck, I didn't want to keep going, so a lot of the time I gave up before I started.}''

Collaboration imposed another constraint. Participants were often expected to prioritize and converge on a single result, while alternatives that remained only as ideas were difficult to communicate. Colleagues did not always see this tendency as the strength participants believed it to be. P5, a doctoral researcher in computer science, recalled this tension with their advisor in their interview: ``\interview{I do think my tendency to jump between ideas and explore different possibilities is a strength. But that's exactly what made things hard for my advisor. I'm like, `Oh, this seems like a good idea,' and start building something, and then pretty soon something else would seem better, and I'd be off building that instead. So my advisor often says, `Please, focus on just one thing,' a lot.}''

Vibe coding changed these conditions by lowering the cost of turning divergent ideas into working prototypes. With AI handling the initial setup and basic implementation, participants could quickly build, discard, or revisit alternatives instead of committing to one idea beforehand. They could then compare what they had actually made and decide what to keep or change. Working prototypes also made their ideas visible to collaborators. Participants could bring multiple alternatives into discussion and make the choice among them part of the collaboration itself.

P3, a doctoral researcher in computer science, illustrated this process while building a web-based system during the study. They began with several vague design requirements but no clear idea of what to build, while a collaborator wanted a working prototype to discuss. P3 vibe-coded an initial version, then iteratively added, removed, or discarded features as they narrowed down what they wanted. P3 reflected on this process in their diary:
\begin{quote}
``\diary{I had no concrete design direction in mind at all, so it seemed like the right approach for this project was to make something first and then react to what came out, and steer my way toward a better direction. Thus, I just told AI to build whatever. (...) This ended up being something that got me thinking. (...) I really liked that the AI cranked out code so quickly, enabling incredibly rapid prototyping. This project probably went through at least 8--10 prototypes before this direction was settled on.}''
\end{quote}

Looking back on this experience, P3 reflected in an interview: ``\interview{I honestly think having ADHD is kind of an advantage in this environment where implementation has gotten so cheap. It'd be weird not to take advantage of that.}''

\subsubsection{Orchestrating Multiple Tasks without Losing Progress}~\label{subsubsec:divided}

All participants tended to keep multiple tasks and contexts open rather than sustain attention on a single task. As their interest shifted, they moved from one task to another. Unlike the exploration of multiple ideas and prototypes toward the same goal described in §\ref{subsubsec:divergent}, this pattern involved maintaining several distinct goals simultaneously and dividing attention among them. P8, a doctoral researcher with experience in front-end design and software development, described this way of working in an interview: ``\interview{When I'm working on something complicated, it can take a long time. Then I can't keep staring at the same screen the whole time, so I go work on something else and come back later when it comes to mind.}''

However, participants reported that before vibe coding a task advanced only while they were attending to it, because they had to implement everything themselves. Any work they stepped away from simply waited until they came back to it. For this reason, participants had mostly experienced dividing their attention as a distraction. P4 described this in an interview: ``\interview{I used to think that doing five or ten things in parallel was just me making excuses for not being able to focus.}'' Participants therefore tried to prevent their attention from splitting by tightly limiting the scope of their work. P3, who shared an experience of exploring directions through multiple prototypes, described their previous approach in an interview: ``\interview{I only worked on one task a day. Even within a single project, I broke things down and worked on one module at a time. For example, `Today, I'll just implement this sidebar.'}''

Vibe coding decoupled participants' attention from the progress of their work. As agents took over implementation, tasks could continue even when participants turned their attention elsewhere, and the wait time while an agent worked created opportunities to switch tasks and refresh fading attention. Thus, working on multiple tasks at the same time, which had long counted as a distraction, became suited to the new structure of programming work. Implementation now ran in several agent sessions at once, and what fell to participants was orchestrating them: deciding where to attend, when to switch, and which tasks to run side by side. Some participants (11/19) began to manage this division more deliberately, planning where and how to allocate their attention by limiting the number of active sessions and decomposing tasks into parts that could run in parallel.

P18, a doctoral researcher in computer science, showed how the habit P4 had dismissed as an inability to focus could now operate as deliberate coordination. While vibe-coding a timer app during the study, they also vibe-coded a tool to analyze their research data and a Claude Code plugin, as they typically did:
\begin{quote}
``\diary{While one session was working on a complicated task, I worked in another. This lets me switch right around the time my focus starts to fade, which helps me work more efficiently and feel like I've accomplished a lot.}''
\end{quote}

Moreover, P18 did not simply run whatever tasks were available in parallel. They planned each day's task combination in advance, choosing tasks with similar levels of `pressure' while avoiding tasks that required especially careful review. In an interview, they explained: ``\interview{Every task comes with some, let's say, pressure. The pressure levels need to be fairly similar. If one task is too much fun, I can't divide my attention anymore---I just get pulled into that one. So I think it's important to plan which tasks to work on together that day, so there's a good balance of enjoyment across them.}''

\begin{figure*}[t]
    \centering
    \includegraphics[width=0.7\textwidth]{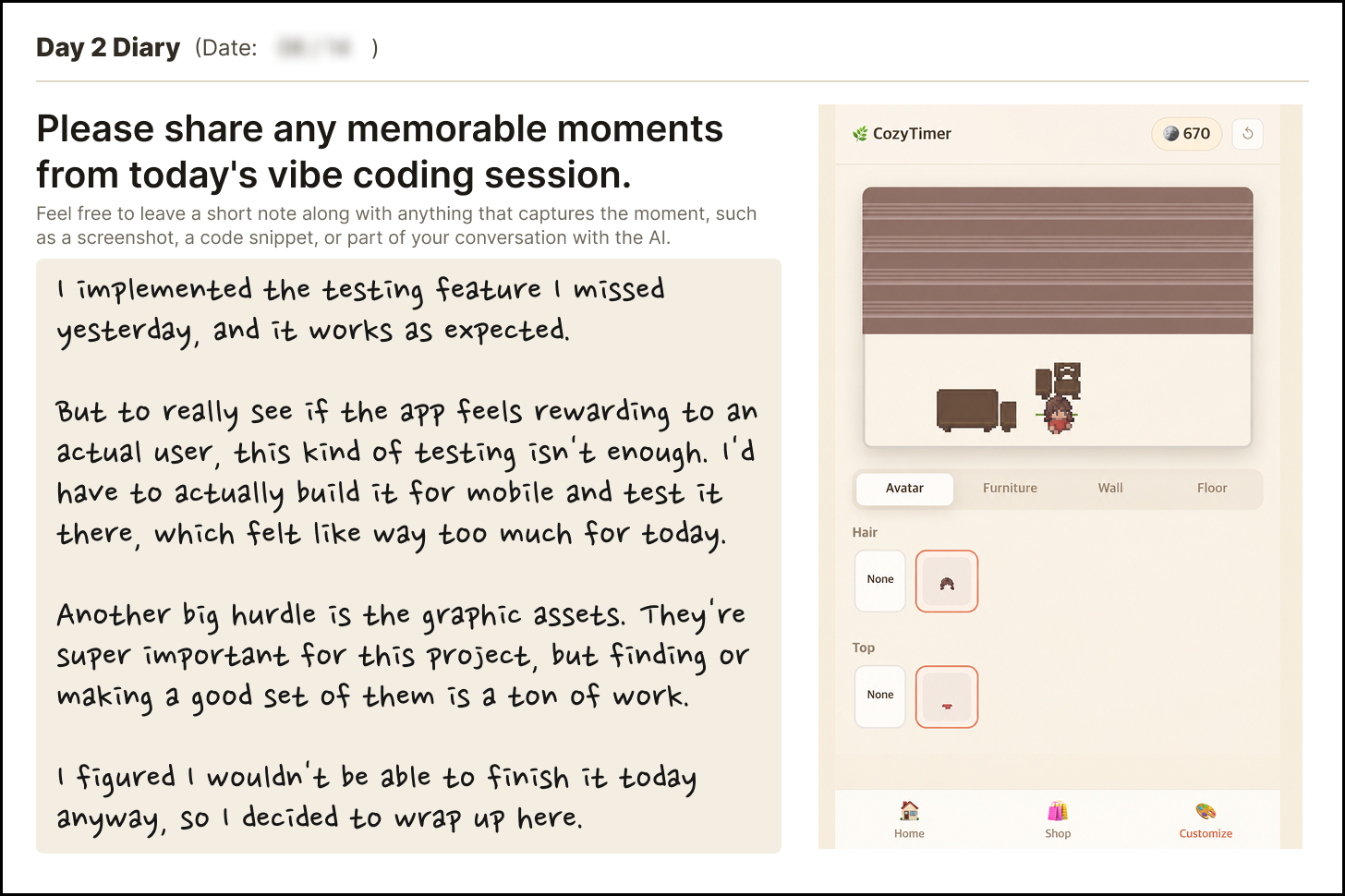}
    \caption{Excerpt from P18's day-2 diary entry about memorable moments from their vibe-coding session, originally recorded in Notion. On the left, P18 describes what they built and why they ended the session. On the right, a screenshot shows the interface of CozyTimer, the web prototype P18 built to reward users for time spent focusing. The note and screenshot text are translated from Korean, and identifying details are blurred.}
    \Description{A two-column diary entry titled "Day 2 Diary" with a blurred date at the top. On the left, under the prompt "Please share any memorable moments from today's vibe coding session," a beige response box contains a handwritten-style note. The participant writes that they implemented a testing feature they missed the previous day and it works as expected, but evaluating whether the app feels rewarding requires building and testing it on mobile, which felt like too much for the day. They also note that finding or creating good graphic assets is a major hurdle, so they decided to wrap up. On the right is a screenshot of a warm-toned mobile app named "CozyTimer," displaying a coin count of 670 at the top. The center shows a pixel-art room with brown furniture and a small avatar. Below the preview are customization tabs and a bottom navigation bar.}
    \label{fig:diary-p18}
\end{figure*}

\subsubsection{Carrying Projects to Completion with Interest-Driven Focus}~\label{subsubsec:focus}

As described in §\ref{subsubsec:divided}, participants often drifted across multiple tasks and contexts at the same time. Yet when they encountered a problem they found interesting or difficult, their focus could last for hours and days, sometimes persisting with problems that others avoided. Participants saw this ability to lock in as one of their strengths. P17, a software developer who also ran a startup, explained in an interview: ``\interview{Even with problems that other people can't solve or don't want to deal with, once my focus kicks in, I can solve them pretty well.}''

However, participants recalled that when they still carried out every step themselves, this focus rarely survived the course of a project. Participants had to move directly from engaging work, such as setting direction, making decisions, and solving difficult problems, to the boring work of repetitive implementation. When they reached these boring parts, their interest dried up and soon they lost their momentum to keep working. P16, a software developer, wrote in their diary:
\begin{quote}
``\diary{I hate repetitive work. Especially when I already know exactly how to do something, just imagining through all the steps makes me feel like I've already done it.}''
\end{quote}

Once lost, this focus did not return easily, and unfinished projects piled up. Participants saw this recurring pattern as a challenge. P8, who had earlier described dividing their attention among several tasks, wrote about their work habits in their diary:
\begin{quote}
``\diary{My work pattern is basically, `Prosperous start, humble finish.' At the beginning, it's so much fun that I put tons of time into it. But to actually finish a project, I have to go through all these annoying steps. I have so many projects that just fizzled out like that, and I sometimes felt like I'm someone who starts countless things but actually finishes none of them.}''
\end{quote}

Vibe coding removed this break in the work. As agents took on the repetitive implementation, the interesting work of deciding what to build and setting its direction became continuous rather than interrupted. For most participants (18/19), the sustained focus they had always been capable of could now run from an idea all the way to a working result, and it carried projects to completion that they would previously have abandoned midway.

P17 illustrated this shift while migrating their iOS app to Android during the study. When the work reached parts that would previously have made them lose interest, they handed those parts off to the agent and made substantial progress over three days. They wrote:
\begin{quote}
``\diary{Coding agents are like a pacemaker that keeps me going as a software developer. Thanks to them, I was able to finish a project and actually release it to users.}''
\end{quote}

When asked what would have been different without vibe coding, they replied in an interview: ``\interview{I probably wouldn't have finished it.}''

\subsubsection{Expanding Their Roles in Programming Work}~\label{subsubsec:roles}

The strengths described above each reshaped a different part of participants' work: how they found what to build from their divergent ideas, orchestrated parallel tasks, and carried projects to completion. But their effects did not stop at the level of individual tasks. Participants reported that they now trusted what they could accomplish as programmers. Finishing what they had started showed them that they could turn ideas into working products and follow through on that work. P17, who had earlier written that vibe coding enabled them to finish a project for the first time, described having struggled so much as a software developer that they felt their ADHD traits had ``\interview{ruined the career.}'' However, through vibe coding, they found a way to continue working as both a software developer and an entrepreneur. In the diary, they reflected:
\begin{quote}
``\diary{I could never stay focused for long, and my motivation never lasted, so I gave up quickly. It felt like coding agents had given me wings. (...) After bringing an idea to life and seeing it through for the first time, I think the confidence and sense of accomplishment helped me take on more than before and stick with things longer.}''
\end{quote}

This change extended beyond how participants saw themselves. Participants also observed that how they naturally worked now matched what vibe coding asked of developers. P11, who worked across research and software development at a startup, described what they heard from neurotypical colleagues after adopting vibe coding in an interview: ``\interview{There is something people around me have talked about a lot. Before, software developers could write a few lines of code and just think about that. But once they started vibe coding, (...) they had to think about many different things and keep coming up with new ideas, instead of focusing on a single task. Everyone now needs to work like an orchestrator, and my colleagues say that they feel much more fatigued overall.}''

No longer limited to the narrow scope their work had once been held to, some participants (9/19) reported that they expanded beyond building a single feature to working across domains or shaping the overall direction of projects, and that their workplaces began to value their contributions accordingly. P11 was one example. Although their primary role had been research, vibe coding enabled them to take on programming work as well. They described changes in both the scope of their work and their compensation during an interview: ``\interview{Actually, programming wasn't my main job. I was a product researcher. (...) I think vibe coding has broadened the range of work I do, and I'm also one of the people at the company who's pretty good at using vibe coding, so I think things like my salary have improved as well.}'' P16's account showed a similar widening, in which vibe coding created room for traits that conventional programming environments had previously constrained: ``\interview{Before, it felt like the scope got narrowed down for me whether I wanted it or not. But now I can work productively across several areas in parallel with vibe coding, so I'm building the deployment infrastructure, backend, web app, and mobile app, all at once.}''

\subsection{Tensions and Values around Broadened Contexts, Unstoppable Rewards, and Steadiness}~\label{subsec:tensions}

As §\ref{subsec:strengths} showed, participants came to see as strengths the traits they had previously regarded as difficulties and found opportunities to use strengths that had remained underused. These experiences helped them gain recognition, but also brought new tensions. Like the strengths, these tensions arose where vibe coding met participants' ADHD-related traits.
In this section, we investigate how the wider context created by divergent ideas and parallel tasks fell on a long-standing difficulty with keeping track of work, and how interest-driven focus, no longer broken by boring implementation, lost the point at which it used to stop while continuous rewards blurred the line between accomplishment and exhaustion. We then explore how participants came to value steadiness: sustaining progress during low periods while setting limits on their peaks of engagement.

\subsubsection{Losing Track While Orchestrating Broader Contexts}~\label{subsubsec:orchestration}

As participants explored divergent ideas and orchestrated multiple agents in parallel, they had to manage many more tasks and contexts at once. Many participants (15/19) tried to record their progress and next steps, but keeping such records had long been difficult. P12, a DevOps engineer, explained in an interview: ``\interview{I never used to write my tasks down, and I argued a lot with project managers because of it. Now, if I don't keep records, I become the one who suffers. (...) So, I'm trying to take notes or create tickets in Linear~\footnote{Linear is a web-based issue tracking and project management tool for software development teams. https://linear.app/} to come back later without forgetting. But sometimes I forget to do even that, and then it all falls apart.}''

To cope with this, some participants (9/19) leveraged AI agents to delegate record-keeping. They built systems that automatically tracked progress and tasks, creating shared context for themselves and their agents. P18 explained in an interview: ``\interview{I created a skill~\footnote{Skill, or Agent Skill, refers to a procedural instruction and supporting resources in a folder. An agent discovers and loads it on demand to perform specialized tasks consistently. https://platform.claude.com/docs/en/agents-and-tools/agent-skills/overview} for progress tracking. It periodically records what happened in a \file{PROGRESS.md} file and manages the TODOs, so both the agent and I can immediately see what's going on. I set it up before every project. (...) I know that my working memory is low, so I have to optimize as much as I can.}''

This automation, however, did not completely eliminate the burden. As records accumulated, participants still had to decide what to review. P11 explained in an interview: ``\interview{Even if the AI records what it changed and how, I can't check everything. The longer I work, the more there is. So I only read what seems important and leave the rest for later.}'' When this burden accumulated, it could undermine participants' willingness to continue. Because participants' engagement followed their interest, this could drain the very interest that kept them working. P20 wrote in their diary:
\begin{quote}
``\diary{The gap between what the LLM was doing and what I actually wanted kept widening, and by the time I noticed, too many things had already moved forward in tangled ways. Then fixing it all felt so annoying that I suddenly lost interest.}''
\end{quote}

\subsubsection{Exhausting Themselves with Unstoppable Rewards}~\label{subsubsec:workcycle}

As §\ref{subsubsec:focus} showed, agents took over the boring implementation that had once broken participants' interest-driven focus. But that work had also been a natural stopping point. Once agents removed it, many participants (15/19) lost not only an unwanted interruption but also the signal that had often ended their work for the day. P16, who had written about disliking repetitive work, continued in the diary:
\begin{quote}
``\diary{But when I'm vibe-coding, I just have to imagine the process and the result in my head, and AI does the whole thing for me. So I get carried away and end up working till dawn a lot of the time. Just telling myself, `one more, just one more.'}''
\end{quote}

The pace of the feedback made it even harder to disengage. AI quickly produced code or explanations, giving participants an immediate sense that something was happening. This sense of progress could draw them toward the next instruction rather than checking what the agent had produced. P5, who had earlier described generating one alternative after another, reflected in their diary:
\begin{quote}
``\diary{I started to think that vibe coding was reinforcing stimulation-seeking. (...) It felt like sitting in front of a slot machine, waiting for a result. The problem wasn't actually being solved, but the screen kept filling up as the AI changed code and generated explanations. That made it feel like a lot was happening and that I was working hard. But reading what appears on the screen isn't the same as actually solving the problem. At some point, I stopped distinguishing the two and focused only on the AI's output.}''
\end{quote}

This blurred sense of progress made excessive stretches of work feel productive. Reaching a usage limit could even feel like proof of a focused and satisfying day. P6, an undergraduate in computer science with front-end development experience, spent the first day of the study building a web-based study planner with social features. They wrote:
\begin{quote}
``\diary{Usually when I get home, I just lie down and look at my phone. But designing the UI/UX with Claude Design was fun, so I kept working after I got home. Eventually, I hit the usage limit. I was satisfied, like I'd really focused and enjoyed the work.}''
\end{quote}

Yet as this cycle of prompting and reward continued, participants often stopped only when an external constraint intervened, such as a usage limit or physical and cognitive exhaustion. P2, a doctoral researcher in computer science who completed nearly all their work for the study on the first day, explained in an interview: ``\interview{There's almost nothing that makes me stop, except I'm satisfied with the result. I don't think I can stop vibe coding on my own unless something outside my control happens, like hitting the usage limit or having another plan to do, or unless I'm completely exhausted physically or cognitively.}''

When repeated across days, this cycle disrupted participants' routines and sometimes led to burnout. P6, who had worked until reaching the usage limit on the first day, wrote on the third day:
\begin{quote}
``\diary{I was so exhausted that I ended up sleeping most of the day. I think my routine's just completely wrecked.}''
\end{quote}

They eventually dropped the planned social features and finished the study with a smaller goal. The distance between the satisfaction and the exhaustion was only two days.

\subsubsection{Steadiness as a Value of Their Own}~\label{subsubsec:steadiness}

As shown in §\ref{subsubsec:orchestration} and §\ref{subsubsec:workcycle}, vibe coding created two pressures that worked against participants' ability to keep going. The burden of orchestrating broader contexts accumulated until it could undermine participants' willingness to continue, and the removal of natural stopping points made it difficult to end a work session before exhaustion. Both raised the same question: how to sustain a way of working that vibe coding had made possible.

The question itself did not begin with vibe coding. Participants described having long dealt with a work rhythm in which their output rose and fell sharply---when a task did not interest them, they struggled to start or finish it; when their focus held, they could complete a large amount of work in a short time. Their swings in work sometimes became swings in daily life. P13, a game developer, reflected on this pattern in an interview: ``\interview{I used to be like this too. But when I look at the ADHD software developers around me, when they're not working, they're really not working, and when they are, they pull all-nighters at the office. Then they come in late the next day, and leave that much later, and the whole pattern just keeps repeating.}''
These fluctuations also shaped how others perceived their work. P12 explained in an interview: ``\interview{I've always been told that when something really grabs me, I do the work of three people. But when I'm out of it, I do half a person's work. My coworkers know that's just my style.}''

As participants used vibe coding, what they came to value was not how much more they could produce, but a rhythm they could sustain. One half of that rhythm was keeping work from stopping altogether during low-focus periods. During an interview, P12 called this ``\interview{raising the floor}'': ``\interview{I think it's important to find some direction and keep moving somehow, even when nothing is coming out. (...) Vibe coding helps me make at least a little progress when I really don't want to do anything.}''

The other half was knowing when to stop. As §\ref{subsubsec:workcycle} showed, excessive focus could disrupt participants' routines and lead to subsequent low-output periods. P13 described the balance they sought in an interview: ``\interview{Even on days when I can't focus well, I try to do a little. And even when everything is going really well, I stop at a reasonable point. Being able to keep going without big highs and lows is important to me.}''

Steadiness was therefore a standard participants developed from experience: raising the floor of the low days and capping the height of the good ones. It was also a standard of participants' own making. Their workplaces had accommodated the swings, and the tools rewarded continuous engagement; the criterion for a sustainable rhythm came from participants themselves, out of having lived through both ends of the swing.

\section{Discussion}~\label{sec:discussion}

In this section, we discuss how vibe coding redraws the boundary between challenge and strength in programming by aligning with ADHD software developers' existing ways of working and turning them into recognized competence that expanded what they could take on. We then examine this condition through the lens of ability-based design. We argue that although vibe coding draws on abilities these developers already have, it interacts with their cognitive traits to create new burdens and leaves them to adapt on their own under neuronormative expectations of rapid, continuous progress. Drawing on these insights, we propose design implications that place accountability on vibe coding tools so developers can sustain their work over time.

\subsection{Redrawing the Boundary Between Challenge and Strength in Programming Work}~\label{subsec:redrawing}

Programming has never demanded a fixed set of abilities. As the means of programming moved from wiring to assembly, to high-level languages, and to autocompletion, the abilities programming demanded shifted with them, and each set in turn was accepted as what programming requires~\cite{ensmenger2012computer,MeskeEtAlVibe2025}.
The same logic decides how neurodivergent software developers are described~\cite{AustinEtAlNeurodiversity,CopeEtAlStrengths2022}. Which of their traits are described as talents is decided by the work in which those traits were first noticed, and that description in turn decides the range of work they are given~\cite{AnnabiEtAlIts2017}.
Whether a trait counts as a strength is therefore settled not by the trait alone but also by what the developer has to carry out themselves. Seen against this history, vibe coding is not exceptional. It divides the work differently, and this time the traits that division calls for are ones conventional programming had constrained~\cite{LiebelEtAlChallenges2024, NewmanEtAlGet, GamaEtAlUnderstanding2023}.

Our findings show that traits ADHD software developers already had came to work as strengths under vibe coding. They created and compared alternatives rather than committing to one in advance, kept several tasks open at the same time, and focused deeply on problems they found interesting or difficult. Conventional programming had constrained each of these differently, raising the cost of a first attempt, treating divided attention as a distraction to be narrowed away, and breaking deep focus at the repetitive implementation that followed. Yet under vibe coding the same traits let them set a direction (§\ref{subsubsec:divergent}), orchestrate parallel tasks (§\ref{subsubsec:divided}), and carry a project through to a working result (§\ref{subsubsec:focus}). These strengths are in line with what prior work describes programming expertise as now requiring~\cite{sarkar2025vibecoding, MeskeEtAlVibe2025,huang2025professional}. Thus, vibe coding gave ADHD software developers no new ability but lifted the requirement that one person carry out every step of implementation, and \textbf{what vibe coding now takes for granted is how they were already working.}

The consequences did not stop at what these developers could do but reached what they were taken to be capable of and what they were given to do. Some participants such as P16 moved from building single features to working across domains and shaping the direction of projects, and their workplaces valued that wider contribution accordingly (§\ref{subsubsec:roles}). This reverses a pattern that prior work has consistently recorded. Neurodivergent software developers have been able to gain recognition by disclosing their neurodivergence and asking for accommodations, by entering a neurodiversity hiring program, or by bringing themselves, through strategies of their own making, up to a standard of the good programmer that was set neurotypically~\cite{NewmanEtAlGet, AustinEtAlNeurodiversity, KrzeminskaEtAlAdvantages2019,GamaEtAlSocioTechnical2025}. As ADHD software developers vibe-coded, which favored how they were already working, that way of working was recognized not merely as a strength of ADHD but as competence at the work as it had changed. For those whose roles widened, the scope of their work followed from what they could now carry through rather than from their neurodivergence: instead of these developers adjusting to the work, the work had come to match how they already worked.

\subsection{Placing the Burden of Change on ADHD Software Developers}~\label{subsec:burden}

Vibe coding asked ADHD software developers for abilities they already had (§\ref{subsec:redrawing}). What changed was not these developers but what programming demanded of them. Accessibility research within HCI has long argued for this, holding that when people are excluded, it is the environment and the technology that should change rather than the people themselves~\cite{mankoff2010disability, le2024human}. Ability-based design carries that argument into design practice, replacing the question of what a person cannot do with the question of what they can~\cite{wobbrock2011ability}. At its core, ability-based design puts two questions to any technology. The first, ability, asks whether the technology calls on what the user can do in the task and context at hand. Vibe coding answers this question. The abilities it calls on are the ones ADHD software developers already had, and it took them as they were rather than asking them to change first.

Vibe coding does not yet answer the second question of accountability. It asks whether the technology, not the user, changes when the work goes wrong. But \textbf{when the work went wrong under vibe coding, it was the developers who shouldered the burden of the change.} To keep track of wider contexts, ADHD software developers had to build their own tracking workarounds, while the tool kept generating output without taking them into account (§\ref{subsubsec:orchestration}). Likewise, because the tool had no criterion for stopping, their work often ended at a usage limit or in exhaustion (§\ref{subsubsec:workcycle}). Whatever workarounds ADHD software developers add on their own, the tool learns nothing about the users, and the problems accountability would have handed to the tool stay with them as long as they keep using it. This aligns with a body of research that has documented a similar pattern, arguing that the access users must make for themselves is conformity to a norm the technology leaves intact rather than access, and that a technology can claim accessibility only when it takes the change upon itself~\cite{JohnsonEtAlDont2026, ChenEtAlProgrammers2026, GlazkoEtAlAutoethnographic2025}.

\textbf{Yet under the tool's current measure of success, these tensions can look like productive work rather than failures.} Vibe coding favors rapid iteration, and AI programming tools aim to keep the developer's flow uninterrupted~\cite{PimenovaEtAlGood2025, KuoEtAlDeveloper2026, PuEtAlAssistance2025}. In doing so, they minimize friction, leaving little room for mechanisms that help developers pause or reconsider~\cite{CoxEtAlDesign2016, DalsgaardDesigning2025, MongeRoffarelloEtAlDefining2023a}. Together, these design choices reward the fast, linear, and uninterrupted output that a neuronormative standard equates with competence, while treating neurodivergent ways of working as something to mitigate~\cite{JamshedEtAlRethinking2025, SpielEtAlADHD2022}. Under this standard, every tension in §\ref{subsec:tensions} was a success: records too long to review meant a great deal of work had been done, and a night that ended at the usage limit meant the tool had been used well. Nothing counted as failure, so nothing signaled that anything needed fixing. Under a standard by which the work never goes wrong, the tool had no reason to change.

Therefore, for vibe coding to meet accountability, it needs a new criterion for judging what has gone wrong for the user. Our findings show where such a criterion can come from: steadiness, the value ADHD software developers such as P12 and P13 arrived at as they worked with vibe coding (§\ref{subsubsec:steadiness}). Steadiness may resemble the consistent output that neuronormative expectations reward, but it pairs two things that crip time scholarship also holds together: the wish to stay in step with the world and the need to stop even when one wants to keep going~\cite{samuels2017six,JamshedEtAlRethinking2025}. Raising the floor helped P12 keep moving on low-focus days, whereas capping high-output days let P13 stop at a reasonable point (§\ref{subsubsec:steadiness}). Drawn from developers' own experience, steadiness asks the tool to adjust to this fluctuating rhythm rather than leaving the developer to adjust to the tool, without prescribing when to stop or continue~\cite{HomewoodEtAlCripping2025, WilliamsEtAlArticulations2021}. With steadiness as the criterion for judging what has gone wrong, a vibe coding tool can begin to judge not only whether the work is progressing but whether the developer can sustain it.

\subsection{\texorpdfstring{Design Implications for Accountability Toward Steadiness in Vibe Coding Tools}{Design Implications for Accountability Toward Steadiness in Vibe Coding Tools}}~\label{subsec:implications}

In this section, we present three design implications for vibe coding tools, grounded in ADHD software developers' experiences. Following ability-based design~\cite{wobbrock2011ability}, these implications place accountability for steadiness in the core tool itself, directly supporting ADHD software developers while also benefiting the broader developer population. Specifically, we focus on preserving nonlinear exploration, coordinating concurrent agent work around the developer's shifting attention, and restoring the conditions for stopping. The first two absorb context and coordination overhead to protect the lower bound of steadiness on low-focus days, while the third addresses both by helping developers stop before exhaustion and resume cleanly.

\subsubsection{Preserving Branches of Exploration in a Nonlinear Development Environment}~\label{subsubsec:nonlinear}

ADHD software developers formed their direction by building and comparing multiple prototypes from their divergent ideas (§\ref{subsubsec:divergent}). Yet tracking this broadened context required record-keeping and review that tools did not share (§\ref{subsubsec:orchestration}). To address this, vibe coding tools should \textbf{preserve branches of exploration as part of the working process,} so developers do not carry that overhead alone.

Current vibe coding tools already store conversation histories and code states, and participants such as P18 automated progress tracking in files like \file{PROGRESS.md} (§\ref{subsubsec:orchestration}). However, these records capture what changed in chronological order rather than the reasoning across alternatives: what question an attempt tested, what the developer learned, why they set it aside, and what remained undecided. As these records accumulate, developers read only what seems important and leave the rest for later (§\ref{subsubsec:orchestration}). Without a structure that connects alternatives across branches, returning to an earlier direction still leaves the developer to reconstruct scattered context from memory or long transcripts.

In practice, a vibe coding tool should organize each attempt's code state, conversation, and execution outcome into a relational branch map rather than a chronological log. Prior work on interactive graphical workspaces shows how visual exploration histories let users compare alternatives and extend earlier paths rather than reading back through a linear conversation~\cite{ChoiEtAlIdeaBlocks2026, SuhEtAlSensecape2023, LingEtAlInspirationGraph2026}. Adapting this to vibe coding means anchoring a concise brief at each branch when the developer switches away, showing what the attempt tested and left open instead of adding text to a chronological log. Each brief should remain editable and discardable, so that a brief that misreads the attempt does not stand in for the developer's own account. By holding this reasoning in the workspace rather than in developer-built logs, the tool protects the lower bound of steadiness, making it easier to pick exploration back up on low-focus days (§\ref{subsubsec:steadiness}).

For example, consider a software developer vibe-coding a reading log app. They first implement a plain list, then branch to try a bookshelf layout. While implementing it, they set the bookshelf aside because it makes each log harder to browse, and return to the list to consider another layout. When they reopen the list branch, the tool shows not only the code and conversation but also what the developer was evaluating and why they moved on, so they can quickly recall that context and go on to explore another direction.

\subsubsection{Coordinating Agent Work with How Developers Allocate Attention}~\label{subsubsec:attention}

ADHD software developers moved among multiple tasks as their interests shifted. Some went further, such as P18, who deliberately chose which tasks to hold open together so that engaging and demanding work balanced each other (§\ref{subsubsec:divided}). Keeping several tasks open also required tracking their states and continually deciding what to review next (§\ref{subsubsec:orchestration}). Together, these findings suggest that vibe coding should \textbf{coordinate agent work around a shared understanding of the developer's priorities and shifting attention.}

Current coding agents keep task lists within each session, but these lists follow each agent's plan rather than the developer's priorities and attention across tasks. What agents need instead is a shared understanding of which work matters most at the moment, how tasks depend on one another, and which task the developer is currently steering, so that they can distinguish work under active direction from work running in the background. Research on human--multi-agent interaction~\cite{ScheutzEtAlFramework2017, lim2026understanding} and project-centered organization of resources~\cite{KaptelininUMEA2003} provides a foundation for building this understanding. Yet tracking the user's attention risks surveillance, as prior work has criticized technologies that monitor and infer it as intrusive~\cite{lyon2013everyday, SpielEtAlADHD2022}. Agents should therefore coordinate around broad, revisable priorities and explicit handoff cues from the developer, rather than inferring attention through continuous monitoring.

With these priorities and cues, agents can judge whether a pending question is urgent enough to interrupt the developer's current work or whether it can wait until the developer's attention shifts~\cite{KuoEtAlDeveloper2026, PuEtAlAssistance2025}. They can pace their progress relative to one another, slowing a session whose next step depends on a decision the developer has not yet reached in another session, rather than racing ahead and producing work that may need to be undone. And they can keep the developer oriented by surfacing where each task stands and what remains open across sessions, so the developer can focus on steering the work rather than piecing together its current state. Sharing this coordination burden keeps multi-session work approachable when attention is fragmented, further supporting the lower bound of steadiness (§\ref{subsubsec:steadiness}).

For instance, a developer vibe-coding a reading log app has told the tool that designing the layout is the priority today, while data modeling and search are secondary. The search session depends on a data modeling decision that has not yet been made, so the tool advances it only as far as it can. Meanwhile, the data-modeling session finishes and needs the developer's review, but the developer is still designing the layout. Once the developer finishes designing the layout and hands the implementation to an agent, the tool surfaces a brief overview: data modeling is awaiting review, and search is on hold for that decision. The developer reviews the data model, and the tool resumes the search session with the decision it was waiting for.

\subsubsection{Restoring the Stopping Conditions That Support Both Judgment and Execution}~\label{subsubsec:stopping}

Removing repetitive implementation carried focus through to working results (§\ref{subsubsec:focus}), but it also removed the natural ending points that once punctuated a work session. Rapid feedback prompted the next instruction, and some ADHD software developers stopped only when they reached a usage limit or became exhausted (§\ref{subsubsec:workcycle}). Therefore, vibe coding should \textbf{restore the conditions for stopping by creating opportunities to reconsider continued work and supporting the transition out of it,} so that stopping does not rest on momentary self-control alone.

To achieve this, a vibe coding tool should offer periodic checkpoints built from the record it already holds. From the conversation history and execution results, it can show what the software developer set out to do, what has been confirmed, and what has been added since, presenting changes of direction as context for the decision rather than as deviations to correct. At each checkpoint, the developer chooses to continue or to wrap up~\cite{jung2026your,IqbalEtAlUnderstanding2007,ZhuEtAlDeveloping2022}. Wrapping up saves every open session, pauses running work at a safe point, and prepares each session for resumption. Unlike a sudden usage limit that cuts off work without context (§\ref{subsubsec:workcycle}), an intentional wrap-up leaves clear next steps for returning on a low-focus day, supporting the steady baseline developers like P12 sought (§\ref{subsubsec:steadiness}).

For a developer who finds momentary choice insufficient, the tool could also offer boundaries set in advance, such as holding new executions after a chosen time or requiring a separate configuration change before work resumes~\cite{LyngsEtAlSelfControl2019, LukoffEtAlSwitchTube2023}. However, blocking execution risks paternalism if the tool dictates when work must stop or locks out urgent needs~\cite{spiekermann2006technology, lukoff2022designing, voinea2024paternalistic}. Rather than imposing a schedule of the tool's own, such boundaries should therefore remain opt-in and explicitly overridable. In this way, checkpoints, wrap-up, and opt-in boundaries together address both bounds of steadiness by helping developers cap high-output runs before exhaustion while preserving a steady baseline to return to (§\ref{subsubsec:steadiness}).

For example, a software developer has spent several hours on the reading log app across data modeling, screen design, and search sessions. At a checkpoint they set earlier, the tool shows that the original goal, a working prototype of the bookshelf screen, is finished, and that search filtering and a settings page have been added since. The developer decides to wrap up. The tool saves all three sessions, pauses the search session at a safe point, and prepares each for resumption. An evening boundary configured earlier then holds new executions until the next morning, when the developer reopens the workspace and sees where each session left off.

\subsection{Limitations and Future Work}~\label{subsec:limitations}

In this section, we discuss the limitations of our study that could impact the generalization of the findings. First, although we recruited participants with a range of genders and programming experience, most were in their twenties and were recruited from developer communities and university networks in South Korea. In addition, our sample skewed toward heavy adopters who subscribed to paid plans and already relied on vibe coding for most of their development. The ways in which ADHD traits interact with programming work may differ for developers at later career stages, in different organizational settings, in other cultural contexts, or with less fluency in agent workflows. Future research should include participants with a wider range of ages, career trajectories, cultural backgrounds, and fluency in vibe coding to examine how these conditions shape the relationship between ADHD traits and vibe coding.

Second, the 3-day diary captured participants' current practice rather than long-term change. Because participants had adopted vibe coding before the study, their accounts of how they had worked before it came from interviews, which were anchored in recorded episodes but still drew on recall. Future research could combine comprehensive self-report methods with interaction logs, screen recordings, or observational methods over longer periods to examine how ADHD software developers' relationship with vibe coding develops over time.

Third, our qualitative study examined how ADHD software developers experienced the strengths and tensions of vibe coding without including a comparison group of software developers without ADHD. It therefore does not establish whether these experiences are more common or more pronounced among ADHD software developers. Future studies could quantify these differences across developers with different cognitive characteristics and working styles.

Fourth, participants used a range of vibe coding tools, but we did not systematically compare specific tools or models. We therefore cannot determine how differences in code presentation, conversation management, or concurrent task support contributed to the strengths and tensions we identified. Future research should examine how these design choices and model capabilities support or constrain ADHD software developers' working styles and evaluate our design proposals in specific environments.

Finally, we documented gains in confidence and expanded roles but did not systematically examine tensions in professional identity, including concerns about losing skills or becoming dependent on AI. These gains therefore do not establish that participants' identity-related experiences were uniformly positive. Future research should examine how such opportunities and concerns coexist as ADHD software developers come to understand their expertise and role in agent-mediated programming.

\section{Conclusion}

This paper explored how ADHD software developers experienced their strengths, tensions, and values in vibe coding through 3-day diaries and follow-up interviews with 19 participants. We found that delegating implementation to agents enabled participants to turn multiple ideas into prototypes they could compare, move among tasks while agents continued implementation, and stay engaged with projects through to completion as agents handled repetitive work. These experiences also expanded some participants' confidence and professional roles, illustrating how changes in programming work can change which traits are recognized as strengths. Yet broader contexts and fewer stopping points left participants managing new burdens and working into exhaustion. Participants valued steadiness: making progress when focus was low and stopping before intense focus disrupted their ability to work and live across days. We conclude with design implications for preserving exploration contexts, coordinating agent work with software developers' attention, and supporting stopping and resumption, so that tools share responsibility for sustaining the ways software developers want to work. This work contributes to HCI by showing how vibe coding can bring ADHD software developers' existing abilities into use while creating new demands for support, and by grounding that support in the work rhythms developers themselves value.

\bibliographystyle{ACM-Reference-Format}
\bibliography{reference}

\appendix

\end{document}